\documentclass[conference]{IEEEtran}
\IEEEoverridecommandlockouts

\newcommand{\benchmarkname}{HyperRPCBench} %
\newcommand{\hyperscaler}{Google} %

\newcommand{\protobuf}{protobuf}

\newcommand{\grpc}{gRPC}

\newcommand{\junsunmod}[1]{#1}

\usepackage{listings}
\usepackage{xcolor} %
\usepackage{subcaption} %
\usepackage{multirow} %
\usepackage{enumitem} %
\usepackage{booktabs} %
\usepackage{array} %

\usepackage{cite}
\usepackage{amsmath,amssymb,amsfonts}
\usepackage{algorithmic}
\usepackage{graphicx}
\usepackage{textcomp}
\usepackage{xcolor}
\usepackage[hyphens]{url}

\def\BibTeX{{\rm B\kern-.05em{\sc i\kern-.025em b}\kern-.08em
    T\kern-.1667em\lower.7ex\hbox{E}\kern-.125emX}}
\begin{document}

\pdfpagewidth=8.5in
\pdfpageheight=11in

\newcommand{\iscasubmissionnumber}{270}

\pagenumbering{arabic}

\title{Remote Procedure Call Accelerator Scheduling for Hyperscale Workloads}

\author{
\IEEEauthorblockN{Abraham Gonzalez\IEEEauthorrefmark{1}\IEEEauthorrefmark{3}\IEEEauthorrefmark{4}, Junsun Choi\IEEEauthorrefmark{1}\IEEEauthorrefmark{2}, Sagar Karandikar\IEEEauthorrefmark{2}, Jichuan Chang\IEEEauthorrefmark{3},\\
Yakun Sophia Shao\IEEEauthorrefmark{2}, Parthasarathy Ranganathan\IEEEauthorrefmark{3}, Borivoje Nikoli\'{c}\IEEEauthorrefmark{2}, Krste Asanovi\'{c}\IEEEauthorrefmark{2}}
\IEEEauthorblockA{\IEEEauthorrefmark{2} University of California, Berkeley \quad \IEEEauthorrefmark{3} Google}
\IEEEauthorblockA{\{abegonzalez, jichuan, parthas\}@google.com \quad 
\{junsun, sagark, ysshao, bora, krste\}@berkeley.edu}\thanks{\IEEEauthorrefmark{1}Equal contribution.}\thanks{\IEEEauthorrefmark{4}Work done while the author was also affiliated with the University of California, Berkeley.}
}

\maketitle
\thispagestyle{plain}
\pagestyle{plain}

\begin{abstract}
The remote procedure call (RPC) is a key aspect of modern microservice-based hyperscale applications as an inter-process communication mechanism. 
At many hyperscale providers, the ``RPC tax'' associated with processing calls is growing faster than compute, placing greater demands on hardware needed. 
To address this, hyperscale systems have employed bespoke silicon to optimize RPCs such as SmartNICs and specialized accelerators, often optimizing shared datacenter tax compute kernels such as serialization, compression, and encryption. 
As contention for such hardware is expected to increase, new scheduling techniques for better hardware utilization are required, including more exploration into online preemptive scheduling of payloads moved across CPUs and accelerators.

To address this problem, we present our work that uses extensive profiling information to optimize the scheduling of RPC payloads across CPUs and RPC accelerators under high accelerator contention. 
We describe and implement novel work-stealing scheduling policies that move payloads from a CPU to an accelerator, potentially redoing work to improve end-to-end latencies. 
To correctly assess the potential of these scheduling methods under high accelerator contention, we built {\benchmarkname}, an open-source stress-testing benchmark suite representative of RPC request and response traffic at Google. %
Using {\benchmarkname}’s payloads running on both a modern Xeon-based server and accelerators implemented and tested with an open-source RISC-V system, we conduct a design space exploration of accelerator scheduling strategies using an accelerator ``work-steal'' model. 
We show that big-data processing platform payloads in particular are amenable to work-stealing algorithms, improving 99$^{\text{th}}$ percentile latency by over 5$\times$ without degrading average latency compared to a simple scheduling policy baseline.
Next, we observe that such policies differ by only 0.3-10.7\% compared to an ideal oracle policy, indicating that the policies are close to an optimal choice.
We demonstrate that the simplest greedy scheduling algorithm is sufficient for the rest of the fleet due to \junsunmod{thread switching} penalties dominating.
Finally, when compared to an x86 proof-of-concept, we demonstrate that the proposed model achieves a latency difference of less than 17\% across all tested payloads.

\end{abstract}

\section{Introduction} \label{sec:intro}

\begin{figure}[t]
  \centering
  \includegraphics[width=\linewidth]{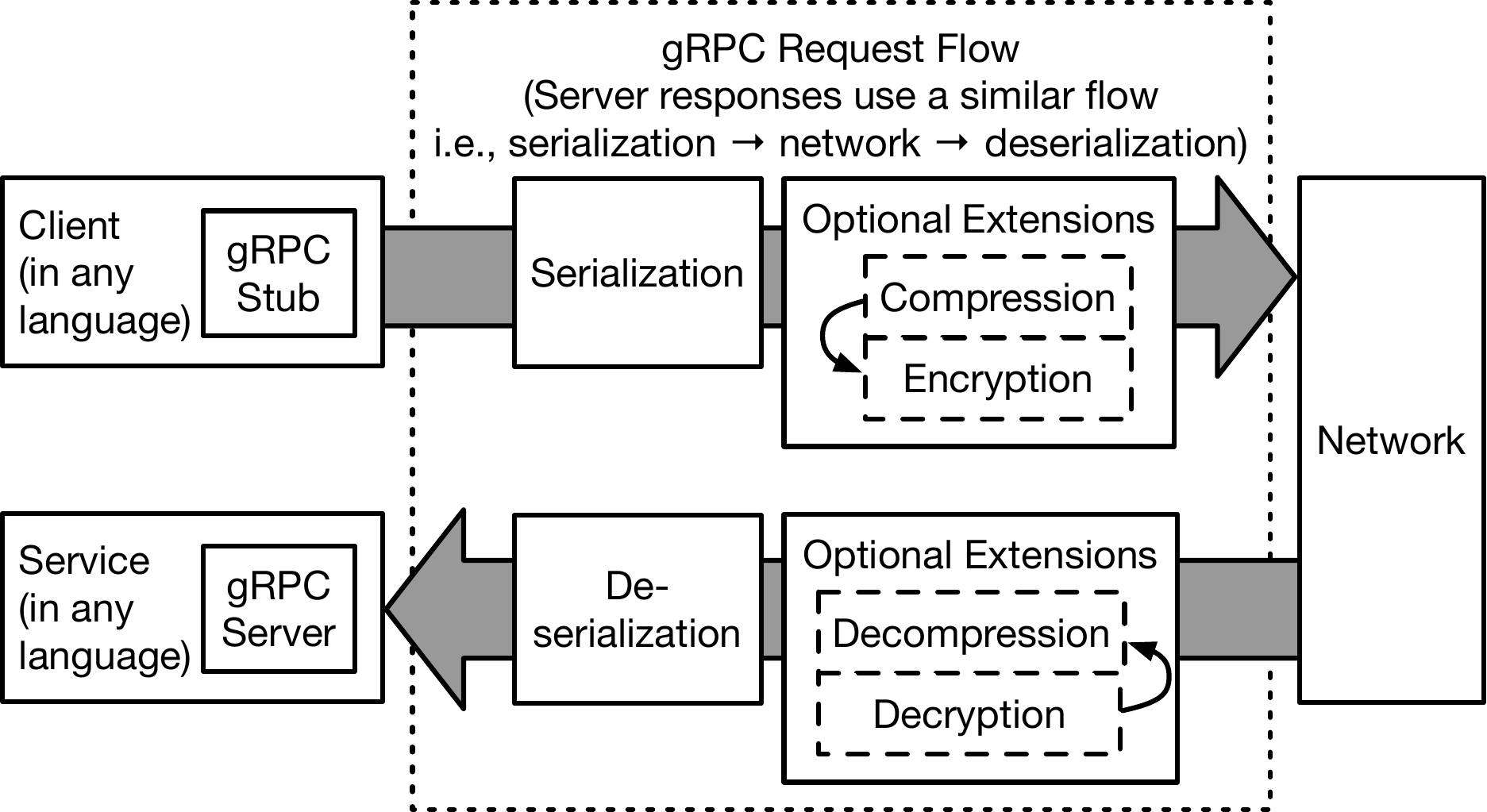}
  \caption{{\grpc} data plane overview.}
  \label{fig:grpcoverview}
\end{figure}

The microservice software architecture is a standard architectural pattern for cloud-native applications, decomposing scale-out applications into many small and loosely coupled applications called microservices.
A key aspect used for this distribution of application logic across microservices is the remote procedure call (RPC) inter-process communication layer \cite{gRPC, ApacheThriftHome, accelerometer}.
RPC architectures, which allow a microservice to invoke a function call on another logical machine, are prominent in the cloud thanks to their implementation flexibility and performance benefits. 
Figure \ref{fig:grpcoverview} depicts one such RPC system, the {\grpc} framework, an open-source framework widely used inside and outside of hyperscalers.
Such an RPC framework connects a client machine to a server machine, which can physically be located on the same or different machines. 
In this connection, protocol buffer objects (protobufs) are sent from the client to the server as payloads where they need to be serialized into a byte stream, then potentially compressed (e.g.,~\cite{GoogleSnappy,oswal2016deflate,deutsch1996gzip,collet2018zstandard}) and encrypted (i.e., any supported encryption mechanism in SSL/TLS). 
Once the objects reach the server machine, the reverse process occurs to decrypt, decompress, and deserialize the objects, allowing the server machine to then start its method implementation.

In recent hyperscale studies, this ``RPC tax'' is growing faster than compute, with around a 30\% annual rate of growth of RPC throughput relative to CPU cycle utilization, while RPC-related functions already account for 7.1\% of CPU cycles~\cite{seemakhupt2023cloud}.
Note that even a small fraction of data center CPU cycles translates into high energy consumption and total cost of ownership~\cite{Google2025Environmental,Laltrello2025TCO}. As microservices proliferate, RPCs will become increasingly critical for connecting different services, placing greater demands on current infrastructure and hardware systems.

At the same time, the expansion of specialized computing has resulted in new purpose-built silicon designed for RPC acceleration. 
SmartNICs and data center processing units (DPUs)~\cite{nitro, 10.1145/3579371.3589077, burstein2021nvidia, lazarev2021dagger, Intel2, IntelSmartNIC} exemplify off-chip acceleration capable of offloading workloads from the host CPU at line rate, while on-chip datacenter tax accelerators and ISA extensions have emerged for serialization, encryption, compression, and additional functions~\cite{intelqat, raghavan2021breakfast,wolnikowski2021zerializer,jang2020specialized, karandikar2021hardware,pourhabibi2020optimus,karandikar2023cdpu, IntelCrypto,Kelly_Nielsen_Nadarajah_Mathane_Schilder_Soni_Pillilli_Parthasarathy_Agarwal_Ferraro_et,abali2020data,RiscvCrypto,ARMCrypto, pourhabibi2021cerebros}.
These on-chip components enable shareable acceleration across RPC stacks and hyperscale workloads~\cite{gonzalez2023profiling, karandikar2023cdpu, karandikar2021hardware}.

As executing RPCs involves interstitial code, subject to other datacenter taxes \cite{kanev2015profiling} such as serialization, compression, and encryption, there is no individual functional bottleneck that can be resolved through one type of specialized on-chip hardware.
Therefore, multiple heterogeneous accelerators are needed for holistic acceleration of the RPC stack.
Since RPC growth is outpacing compute growth and the operations RPC accelerators are handling (e.g., serialization, compression, and encryption accelerators) are also used outside of RPCs (e.g., used for data storage~\cite{karandikar2021hardware} and file format libraries~\cite{karandikar2023cdpu}), these RPC accelerators are scarce resources expected to be under higher contention.
Therefore, finding the optimal scheduling policy to effectively utilize these contended accelerators is crucial for the best end-to-end system performance.

Although scheduling is a mature field, published research focused on RPC accelerator scheduling has been notably absent. This gap comes from a combination of reasons. First, the growth in the RPC tax present in today's data centers is a relatively recent phenomenon arising from the growth of hyperscalers and the widespread adoption of microservices and cloud computing. Additionally, despite the proliferation of RPCs, publicly accessible, fully fledged hardware stacks (including accelerators) and software frameworks designed for RPC systems were unavailable until recently, making it challenging for academic researchers to perform meaningful modifications and experiments.

\begin{figure}[t]
  \centering
  \includegraphics[width=\linewidth]{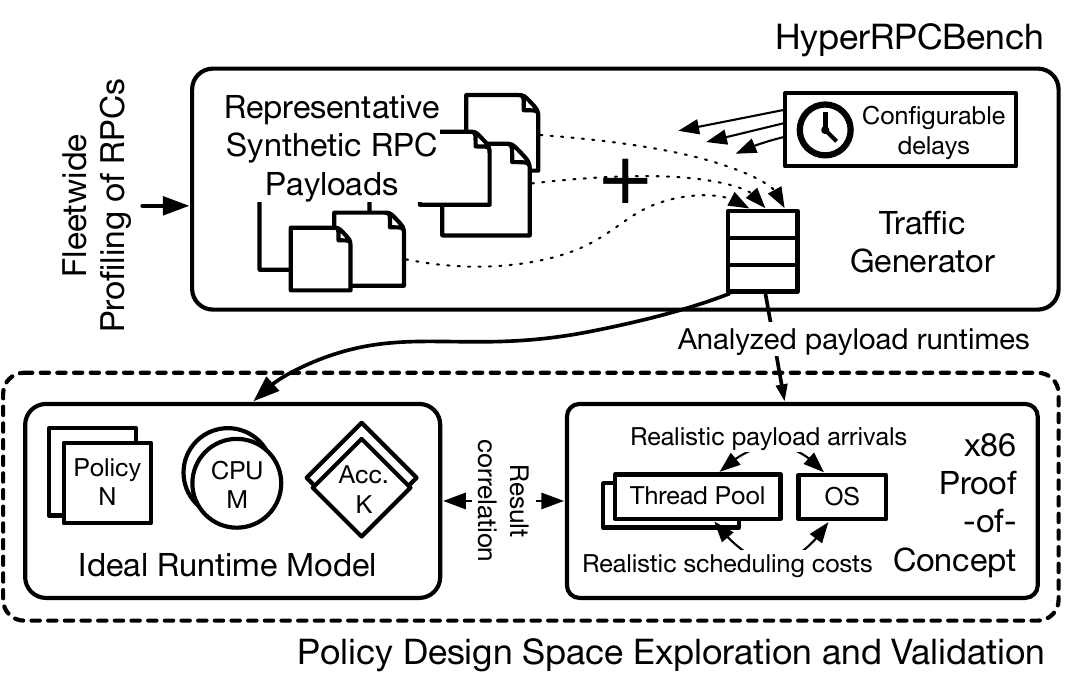}
  \caption{Overall methodology diagram that demonstrates the use of the {\benchmarkname} benchmark suite to conduct a scheduling policy design space exploration with an ideal runtime model and validation against an x86 proof-of-concept.}
  \label{fig:overall}
\end{figure}

This paper establishes that work-stealing scheduling policies with work repetition present an opportunity for optimizing shared RPC-focused accelerators.
To understand the distribution of RPC payload runtimes needed for evaluating this potential, we introduce {\benchmarkname}, a comprehensive open-source benchmark suite capturing diverse RPC shapes and sizes from Google's
fleet data.
Using the open-sourced benchmark, we expose unique characteristics of RPC workloads that give rise to a distinctive scheduling problem building upon yet differing from traditional domains.
Such characteristics motivate online preemptive scheduling similar to existing work, but scheduling across heterogeneous resources (i.e., CPUs and accelerators) requires work repetition due to the lack of shared architectural state between them, changing the cost of scheduling.
Moreover, short RPC payload runtimes elevate thread-management overhead from negligible (as in other environments) to a first-order concern.

Figure~\ref{fig:overall} shows our methodology where we run our ideal runtime model with runtimes of representative RPC payloads provided by {\benchmarkname} for scheduling policy exploration, then validate the model against an x86 proof-of-concept implementation with realistic payload arrivals and scheduling costs.
Our approach systematically investigates scheduling policies under the aforementioned constraints.
We find thread switching penalties make policies prioritizing payloads with short runtimes, which are commonly used in prior work, suboptimal, while work repetition costs favor a non-preemptive policy for programs without runtime variation.
Our contributions are threefold: 

\subsubsection{{\benchmarkname}} We build and release {\benchmarkname}, an RPC benchmark suite representative of diverse fleet-wide payloads from the top 10 services that generate RPC traffic at
Google %
and a set of configurable traffic drivers using such payloads, establishing a representative, publicly available resource for RPC accelerator research.
Our benchmark reveals three key characteristics of RPC workloads: (1) payloads are typically small, with runtimes often in the sub-microsecond or microsecond range, (2) payload sizes and shapes vary significantly across programs and application domains, and (3) certain programs exhibit high runtime and throughput variance, making them amenable to advanced scheduling.

\subsubsection{Work-stealing scheduling policy implementations} We design and implement a novel family of work-stealing scheduling policies, where tasks can be strategically migrated with selective work repetition to optimize overall system performance using an ideal analytical model. These policies represent the first systematic approach to dynamic load balancing in heterogeneous CPU-accelerator RPC environments.

\subsubsection{Design space exploration} We conduct an exhaustive design space exploration of our scheduling policies using extensive profiling data from {\benchmarkname}. We implement our idealized runtime model and validate it against an x86 proof-of-concept implementation with realistic payload arrival rates and thread management costs, differing by under 17\% in average latency across tested payloads. This analysis reveals that big-data processing platform payloads achieve over 5$\times$ improvements in 99\textsuperscript{th} percentile (P99) latency through work-stealing while maintaining average latency, whereas simple greedy algorithms suffice for remaining applications due to \junsunmod{thread switching} penalties.
When compared to an oracle policy, such policies differ by less than 11\%, showing that the policies are close to an optimal choice.

\section{Prior Scheduling Techniques} \label{ssec:prior}
Scheduling techniques to optimize placement of high-value workloads on resource-limited systems span multiple computing domains, from embedded systems to high-performance computing environments, as evidenced by research in queuing theory, scheduling theory, and dataflow modeling (e.g., \cite{lee2005synchronous, eker2003taming}). 
\junsunmod{
While there exists extensive research across individual dimensions, including telemetry-guided approaches, online decision-making, preemptive scheduling, and heterogeneous system scheduling, the convergence of these dimensions with RPC accelerator constraints mentioned in Section \ref{sec:intro} presents new challenges.
We survey prior methodologies, highlighting both how they inform our approach and where adapting them to this intersection of constraints requires new techniques.
}

\subsection{\junsunmod{Telemetry-Guided Scheduling and Optimization}}
Although schedulers can operate with minimal data insights (such as fair round-robin algorithms), increased data insight typically correlates with improved decision quality, enabling schedulers to make high-value decisions.
Examples include the evolution of the Linux thread scheduler from the simple v0.01 round-robin scheduler that lacked runtime prediction capabilities~\cite{seiyame_2023} to various new schedulers focused on reduced energy consumption (e.g., EAS~\cite{eas}), enhanced real-time scheduling (e.g., \texttt{SCHED\_DEADLINE}~\cite{dts}), or general scheduling (e.g., \texttt{CFS}~\cite{cfs} or \texttt{EEVDF}~\cite{eevdf}).

In hyperscale contexts, such telemetry-based optimization has become a standard practice.
Telemetry tools and profiling studies from hyperscalers, such as Google (e.g., Google Wide Profiling~\cite{ren2010google}, Dapper~\cite{sigelman2010dapper}, ASMDB~\cite{ayers2019asmdb}, and VCU~\cite{vcu}) and Meta (e.g., Accelerometer~\cite{accelerometer}), demonstrate how telemetry infrastructure and methodologies have driven software optimizations and motivated novel silicon designs for substantial performance gains.
While these tools focus on profile-guided optimizations (e.g., automated optimization~\cite{chen2016autofdo} and prefetching hint injection~\cite{litz2022crisp, 10.1145/3373376.3378498}), their application to custom silicon scheduling remains underexplored in academic research.

\junsunmod{Our work builds upon these telemetry-driven philosophies for a different objective: minimizing end-to-end latency under contention rather than fair resource allocation, and extending hyperscale profiling methodologies to dynamic heterogeneous accelerator scheduling by using extensive RPC payload runtime profiles to guide resource allocation decisions.}

\subsection{Online vs. Offline Scheduling}
Schedulers differ in when allocation decisions are made.
Online scheduling dynamically distributes work during execution, handling workloads with unavailable or highly variable characteristics.
Examples include greedy algorithms that base decisions on previously observed data, potentially not reaching globally optimal choices due to limited future workload visibility. 
Online scheduling can allocate resources when workloads enter or exit the system, or at fixed time intervals like Linux thread scheduling and scheduling larger tasks that can be divided into time segments~\cite{narayanan2020heterogeneity}.
\junsunmod{We leverage online scheduling for RPC payloads, using profile-guided runtime predictions while adapting to dynamic arrival patterns.}

Offline scheduling appears in embedded systems or real-time environments where meeting deadlines is critical~\cite{sih2002compile, kwok1999static}. With complete advance information, these algorithms can optimally pre-assign resources, but cannot accommodate variable payloads that change during execution common in the RPC domain.

\subsection{Preemptive vs. Non-Preemptive Scheduling}
Preemptive scheduling policies allow workloads to be stopped or moved (i.e., preempted) to another resource when workload priorities change.
These policies are commonly used across multiple domains including CPU thread scheduling (e.g., shortest/longest remaining time first~\cite{schrage1968proof, bansal2001analysis}, or earliest eligible virtual deadline first~\cite{stoica1995earliest, eevdf}) or queue scheduling for better service-level objectives (e.g., optimizing microservice task queuing~\cite{mirhosseini2021musteal,8831216,9065545}).
Similarly, network scheduling, while not conventionally preemptive as transmitted packets need not be resent, prioritizes short remaining ``mice flows" versus ``elephant flows"~\cite{pFabric}. Network scheduling operates at timescales where scheduling overhead has traditionally been treated as negligible relative to flow completion times.
Preemptive scheduling is also used in GPUs to yield resources to latency-sensitive kernels instead of best-effort kernels~\cite{effisha, reef, gpreempt}, maintaining progress through context switch support or by leveraging kernel idempotence.
Our work extends priority-based preemptive scheduling to RPC accelerators under new constraints: heterogeneity of compute, lack of accelerator checkpointing, and short payload runtimes.

Non-preemptive policies ensure work finishes before freeing resources, offering simplicity at the cost of potentially allocating non-valuable work on a resource with no recourse to remove it. Examples include simple FIFO or greedy policies.

\subsection{Heterogeneous System Scheduling}
Early scheduling research focused on homogeneous multi-core CPUs~\cite{meehean2011towards, stoica1995earliest, lee1988multiprocessor}, where resource uniformity simplifies scheduling by reducing scheduling state and scheduler runtime.
As systems became heterogeneous, schedulers adapted to handle heterogeneous CPUs (e.g., ARM big.LITTLE architectures), dynamic voltage frequency scaling (DVFS), and latency-sensitive hyperscale contexts~\cite{topcuoglu1999task, el1990scheduling, maheswaran1999dynamic, ilavarasan2007low, topcuoglu2002performance, 227639,10.1145/3477132.3483542,258884}.
As a subset of this heterogeneity, custom silicon scheduling has grown in recent years, especially with the importance of machine learning workloads.
Works have focused on predicting machine learning accelerator runtimes to schedule workloads on different spatial on-chip accelerators~\cite{10.1145/3613424.3614280, huang2021cosa, kim2025supernova}, custom silicon or GPU scheduling for long machine learning inference pipelines~\cite{zhou2022online, narayanan2020heterogeneity,gupta2011pegasus,10.1145/3600006.3613163}, FPGA and reconfigurable device scheduling~\cite{pellizzoni2006adaptive,guettatfi2020optimal,zhou2007online}, \junsunmod{
and XPU scheduling using preemptible command queues~\cite{shen2025xsched}.
}

As resources become more heterogeneous, when to schedule and what state is shared across resources also becomes even more important over time.
Unlike traditional CPU scheduling, where a thread control block is used to move architectural state across CPUs, moving work from heterogeneous resources is more complex, with many works focusing on transferring state through memory since accelerator and CPU state differ.
Works such as GreenDroid~\cite{swanson2011greendroid,venkatesh2010conservation,goulding2011greendroid}, focus on transferring a smaller state through a JTAG-like scan-chain interface similar to programming an accelerator but through a different control plane API.
\junsunmod{
Critically, existing preemptive and heterogeneous scheduling assumes forward progress is kept without repeating work. However, this assumption differs in our context, where RPC accelerators lack state transfer capabilities.
}

\section{Driving Representative RPC Traffic with {\benchmarkname}} \label{sec:hyperrpcbench}

RPCs are used in a multitude of fleet-wide services, with RPC shapes and sizes varying significantly from service to service.
Until recently, no benchmark suite had a focus on representative RPCs matching existing hyperscale fleet traffic.
Prior cloud-oriented benchmark suites~\cite{sriraman2018mu, gan2019open,ferdman2012clearing,su2025dcperf} targeted full-stack applications and microservices, focused on a mix of benchmarking common infrastructure and specific applications.
Similarly, other benchmarks and tools~\cite{12_2023, kasture2016tailbench, lazarev2021dagger, 10.1145/3544216.3544251} focus on either tail latency measurements, simple network testing and infrastructure, or synthetic packet/flow header generation.
Outside of networking and RPCs, other works focused on benchmarking other parts of the hyperscale stack, such as serialization~\cite{karandikar2021hardware},  compression~\cite{karandikar2023cdpu}, and full end-to-end applications~\cite{10.1145/3575693.3575751}.
\junsunmod{However, representative RPC payloads are crucial for optimized RPC scheduling, since the magnitude and variation of RPC payload runtime determines the effectiveness of more complicated scheduling policies as we later describe in Section~\ref{sec:analysis}.}
{Thus, we released a novel RPC benchmark suite and its extensions, called {\benchmarkname}, enabling other researchers to have access to RPC payloads representative of {\hyperscaler}'s fleet.}\footnote{HyperRPCBench is available at \url{https://github.com/ucb-bar/HyperRPCBench}. Its core synthetic RPC payloads and gRPC traffic driver were also open-sourced as the RPC subsuite of Google's Fleetbench (\url{https://github.com/google/fleetbench}).}

\subsection{{\benchmarkname} Overview} \label{ssec:fleetbench}

{\benchmarkname} consists of two core components: synthetic RPCs created from workloads generating the most RPC traffic in {\hyperscaler}'s fleet and a set of configurable open-source traffic drivers that can match RPC fleet characteristics for a single-fleet machine.

\subsubsection{Synthesized RPC Payloads}

\begin{figure}[t]
    \centering
    \includegraphics[width=0.8\linewidth]{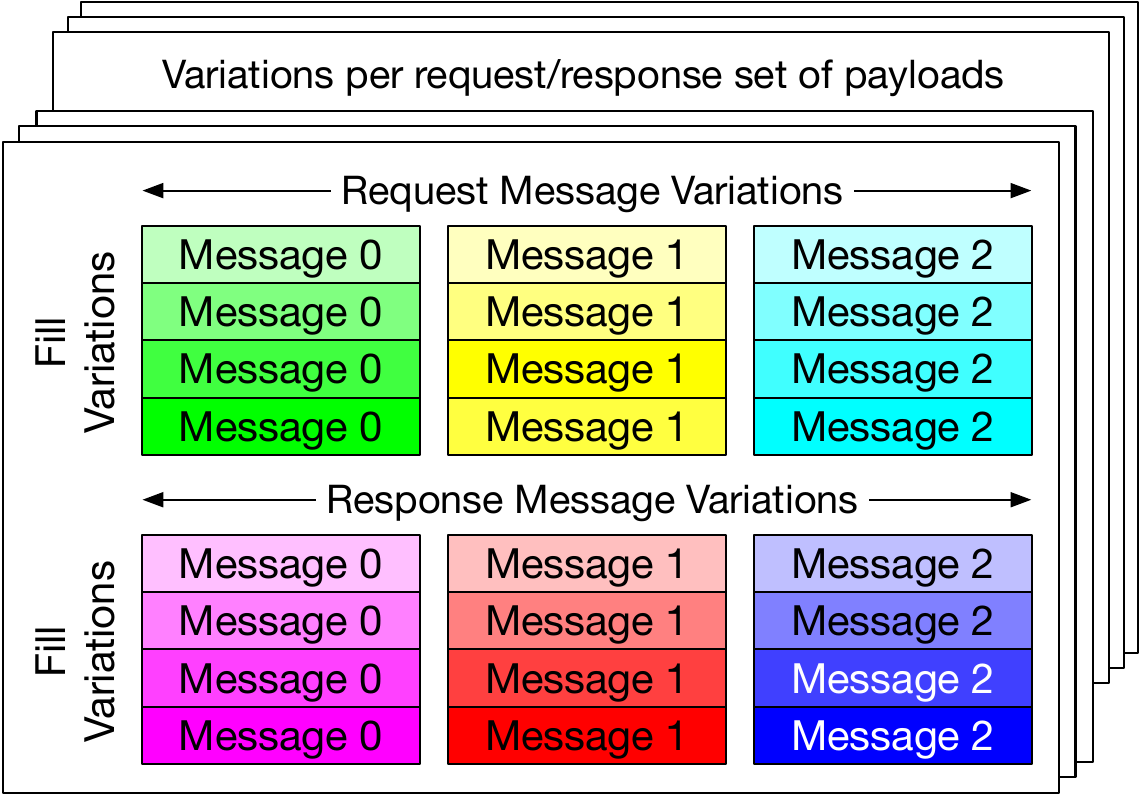}
    \caption{RPC payload variations. For each synthetic service (i.e., programs 0-9 and fleetwide aggregate program), multiple representative synthetic request and response messages are created.}
    \label{fig:rpcpayloads}
\end{figure}

Synthetic representative RPC payloads were created based on the top 10 services that generate the most RPC traffic in the fleet.
For a given service, samples specifying the shape and size of RPC request and response messages
are collected from a fleet-wide sampler that collects dynamic (i.e., runtime) information about the structure of payload messages that are sent.
Sampling collects structural metadata (schema, shape, and field sizes) about a payload, allowing for full reconstruction of the payload structure.
Once a service is sampled, a single payload representing either the response or request RPC message for that service is synthesized with a variety of functions that fill the message with random data matching fleet-wide characteristics, as depicted in Figure~\ref{fig:rpcpayloads}.
In this case, the payloads are synthesized into protocol buffer (protobuf) messages.

\begin{figure}[t]
    \centering
    \includegraphics[width=\linewidth]{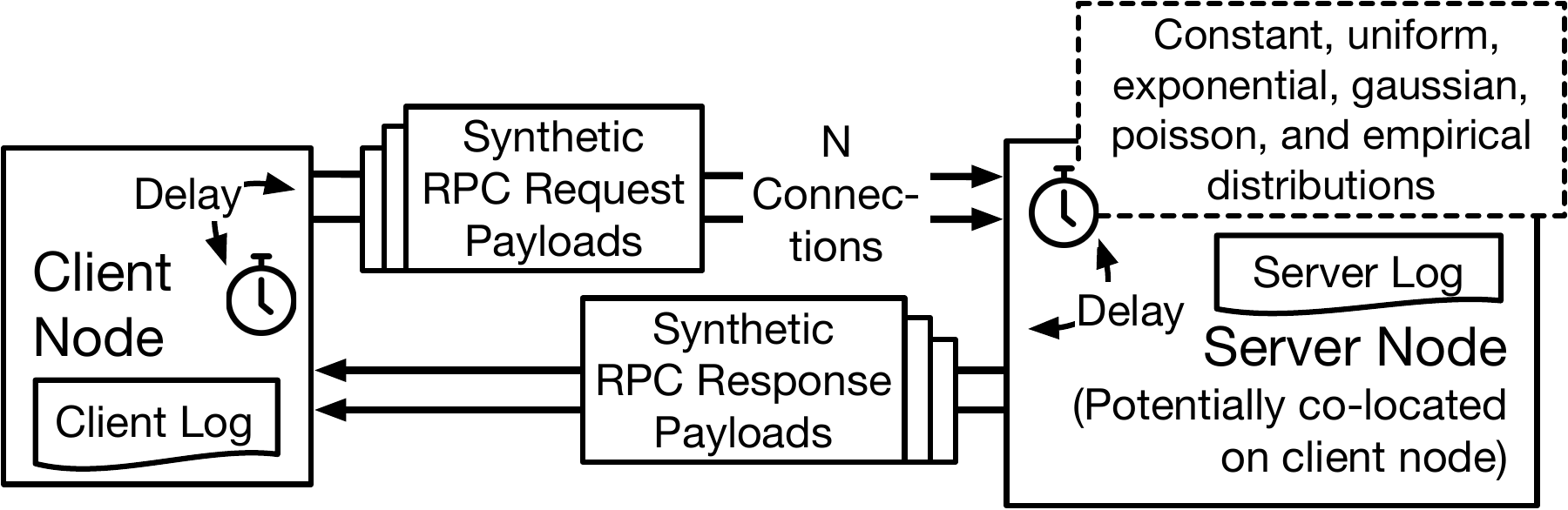}
    \caption{Configurable {\grpc}-based traffic driver where synthetic payloads are sent between a client and server (e.g., configurable server location, number of RPCs, and RPC types).}
    \label{fig:td}
\end{figure}

\subsubsection{Traffic Driver}
The traffic driver, shown in Figure~\ref{fig:td}, uses the synthetic payloads to drive traffic between a single client and a single server RPC setup similar to benchmarks like \texttt{iperf3}~\cite{iperf3}.
The traffic driver uses {\grpc} for the RPC infrastructure, which is commonly used within {\hyperscaler} and other cloud companies, to drive the synthetic protobuf traffic between a client and server.
The traffic driver can run in two modes: networked or local.
In the networked mode, the server and client are running on separate nodes with IP networking between the two, to
measure the performance of sending RPCs through the {\grpc} protocol layer, mainline Linux networking stack, Linux NIC driver, NIC hardware, and the network (links and switches).  Following that, in the local mode, the server and the client are running on the same node with IPv4/6 loopback, to isolate software-only overheads on Linux that do not involve hardware-based changes (including the NIC driver, NIC hardware, and network).
Additionally, the traffic driver can be configured to use multiple {\grpc} connections per client and server, vary the amount of in-flight RPCs being sent,
vary the delay between traffic (e.g., Gaussian delay between requests), and more.

\subsubsection{Additional Features}

To support running the benchmark on open-source RISC-V-attached accelerators amenable to {\grpc}, we supported \mbox{RISC-V}-based compilation of the benchmark in addition to x86 and ARM compilation.
This included modifications to the nesting and field types of protobuf messages to support the {\protobuf} serialization accelerator~\cite{karandikar2021hardware} used in later experiments. 
In addition, instead of using random data in variable-length fields (e.g., \texttt{string} fields), the HyperCompressBench benchmark suite~\cite{karandikar2023cdpu}, which is itself representative of compressed and decompressed data coming from {\hyperscaler}, was used to fill these fields to better match {\hyperscaler} fleet payloads.
Additionally, a new stripped-down non-{\grpc}-based traffic driver was created supporting the core RPC chain, serialization, compression, and encryption.
This additional traffic driver consists of a single master thread that spawns a configurable set of child threads, each of which completes one set of serialization, compression, and encryption for a specific payload before spawning a new thread and terminating itself.
This allows for non-networking-based microbenchmarks to stress test the accelerator workloads without needing Linux networking or a more complex stack like {\grpc}.

\subsection{Payload Runtime Analysis} \label{sec:analysis}

\begin{figure}[t]
    \centering
    \includegraphics[width=\linewidth]{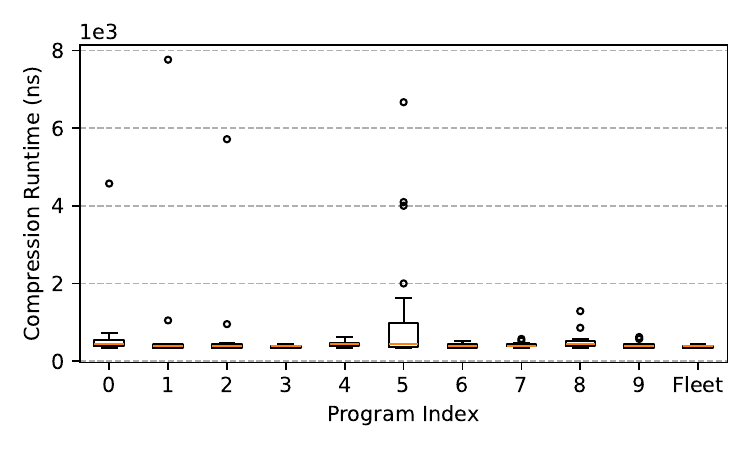}
    \caption{Compression {\benchmarkname} RPC payload variations running on a CDPU~\cite{karandikar2023cdpu} Snappy-accelerated Chipyard SoC. X-axis indexes correspond to programs \texttt{PN} where \texttt{N} is the program number, in addition to a fleetwide aggregate, \texttt{Fleet}. Y-axis horizontal lines are added for visibility.}
    \label{fig:compruntimeacc}
\end{figure}

This subsection focuses on the compression operation runtimes of the representative payloads.
{\benchmarkname} payloads were (de)serialized, Snappy (de)compressed, AES-256 CBC encrypted/decrypted across two systems.
The first system, a \mbox{RISC-V}-based Chipyard SoC running on FireSim, consisted of a Rocket application core attached to accelerators for each RPC stack operation (e.g., serialization, compression, and encryption) tightly coupled to the core. 
The SoC was configured to run on FireSim at 3GHz for all components except for 1GHz DDR3 DRAM, enabling booting Linux quickly, which was necessary to obtain serialized/deserialized payloads for downstream operations (at the time, {\protobuf} utilities could not be used without Linux).
In this system, each RPC stack operation was run on both the Rocket application core and on each accelerator.
The second system, an Intel Xeon 8175M x86 processor running on an AWS EC2 virtual machine with no hardware accelerators, ran each RPC stack operation on the processor core.

\subsubsection{Compression Payload Runtime Case Study}

\begin{figure}[t]
    \centering
    \includegraphics[width=\linewidth]{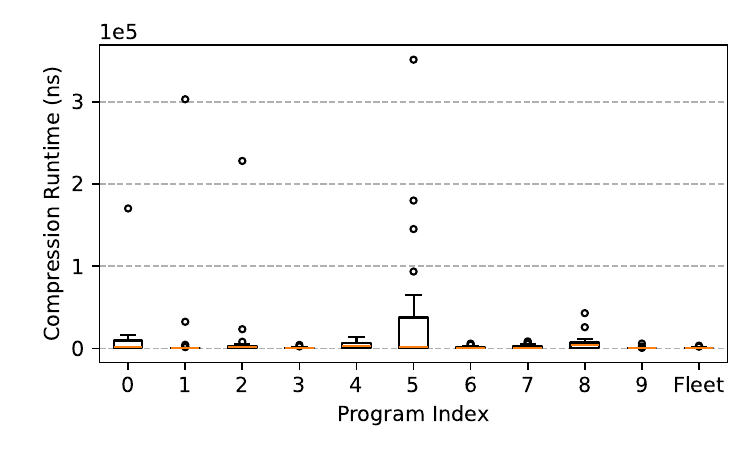}
    \caption{Compression {\benchmarkname} RPC payload variations running on an Intel Xeon Skylake 8175M processor running on an AWS EC2 cloud virtual machine. X-axis indexes correspond to programs \texttt{PN} where \texttt{N} is the program number, in addition to a fleetwide aggregate, \texttt{Fleet}. Y-axis horizontal lines are added for visibility.}
    \label{fig:compruntimex86}
\end{figure}

Figures~\ref{fig:compruntimeacc}~and~\ref{fig:compruntimex86} show the runtimes for the {\benchmarkname} payloads through Snappy compression on the \mbox{RISC-V}-based system and the Intel Xeon system, respectively.
The X-axis shows the requests and responses of different programs in the fleet aggregated into a boxplot.
Focusing first on the fleet-wide characteristics of the messages, we can see that messages are small across all fills, taking significantly less than 1$\mu$s for all variations for the accelerated case.
This behavior is also shown across the majority of top-10 programs, where payloads exhibit little variation and small runtime (under 1$\mu$s or 8$\mu$s on the accelerator or x86 processor, respectively), making them less amenable to complex scheduling. 
Despite this, programs 0-2, 5, and 8 (further referred to as \texttt{PN}, where \texttt{N} is the program number) stand out with larger messages with higher runtimes and more skew.
Specifically, \texttt{P5}, a data-processing workload, shows the greatest variance because its payloads read and write large amounts of data across different users, with message sizes that vary per operation.
Coupled with the runtime size, \textit{\texttt{P5} is shown to be amenable to scheduling}, since its high variance in runtimes and throughputs enables advanced scheduling algorithms to outperform simple scheduling by identifying high-value resource placement opportunities (e.g., use an accelerator).
While less varied than \texttt{P5}, \texttt{P0-2}, other data processing services, and \texttt{P8}, a miscellaneous service, are similarly amenable to scheduling.

\subsubsection{Extension to Other RPC Taxes}
Similar to compression runtimes, the average payload across the fleet is small and runs quickly with little variance when serialized or encrypted, making them less amenable to scheduling.
However, similar to compression runtimes, big-data processing workloads (i.e., \texttt{P0-2} and \texttt{P5}) and \texttt{P8} show similar high variation and larger runtimes relative to the average fleet payload.
Thus, these payloads, across each operation of the RPC stack, are amenable to runtime scheduling techniques since more time is given for complex scheduling and more variance is present in runtimes (and throughputs), allowing for wider choices of high-value resource allocation.

\section{Ideal Runtime Model} \label{sec:runtimemodel}
Given representative fleet-wide RPC payloads, this section focuses on our work to build a runtime model of turnaround times (i.e., the latency of payloads) to measure the impact of different novel scheduling schemes.
This is done by modeling a set of payload runtimes given by {\benchmarkname}, running on a finite set of resources (i.e., CPUs and accelerators), and running a specific scheduling algorithm or policy.

\begin{figure}[t]
    \centering
    \includegraphics[width=\linewidth]{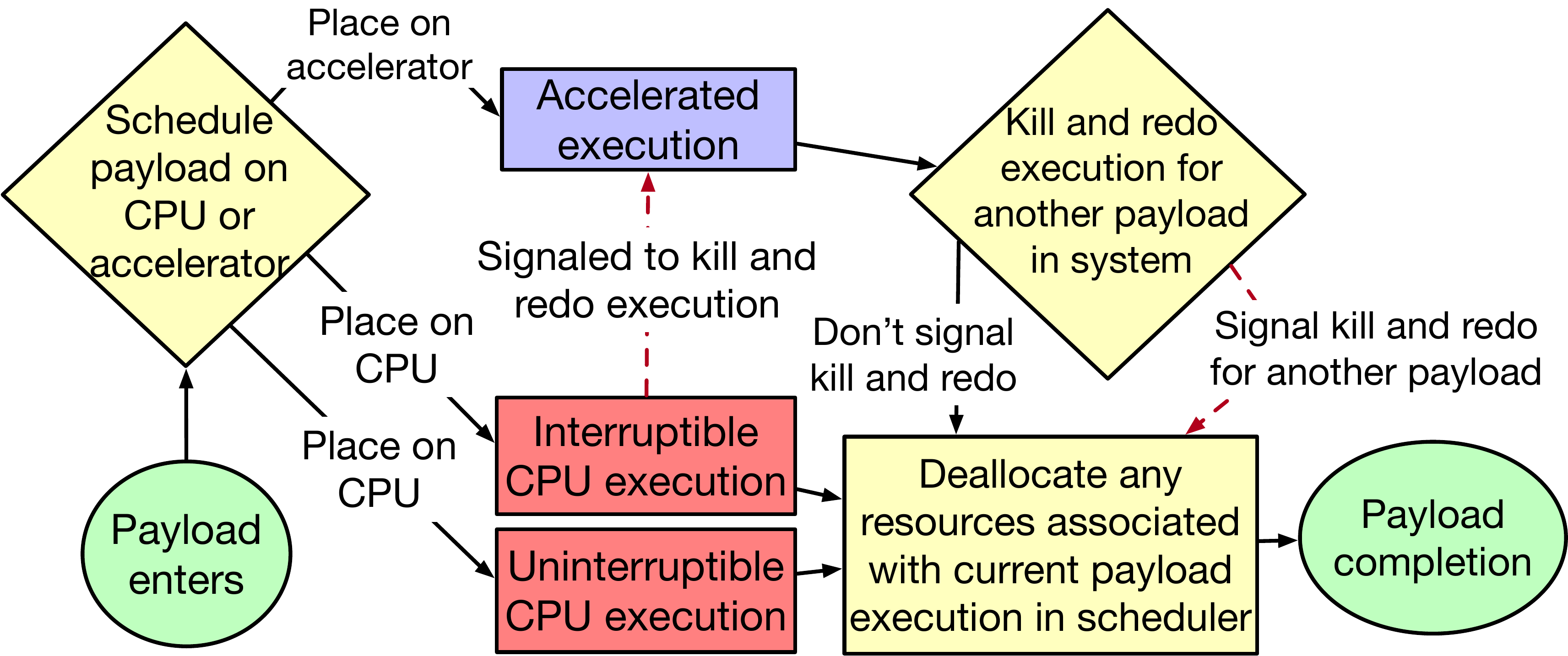}
    \caption{Basic ideal runtime model diagram.}
    \label{fig:basicruntimemodel}
\end{figure}

We first built an ideal per-payload runtime model that can estimate the latency of each of many RPC stack payloads entering the system, given a scheduling algorithm and a set of payloads to use, as seen in Figure~\ref{fig:basicruntimemodel}.
An RPC stack payload (e.g., a serialization payload) can run on either a CPU or on an accelerator, where there can potentially be many of each.
Each accelerator is controlled by a CPU, where a CPU dispatches and manages an accelerator through the operation's lifetime, similar to common accelerator implementations.
Additionally, the model assumes that there are sufficient CPU threads available for compute, such that a CPU can run any compute irrespective of unavailable accelerators.

\begin{figure}[t]
    \centering
    \begin{subfigure}[b]{0.48\textwidth}
        \centering
        \includegraphics[width=\linewidth]{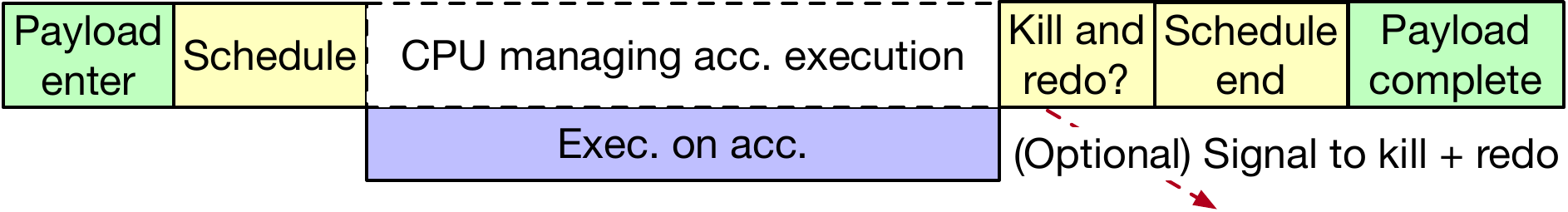}
        \caption{Payload lifetime example where a payload is placed on an accelerator.}
        \label{fig:basicaccruntime}
    \end{subfigure}
    \begin{subfigure}[b]{0.48\textwidth}
        \centering
        \includegraphics[width=\linewidth]{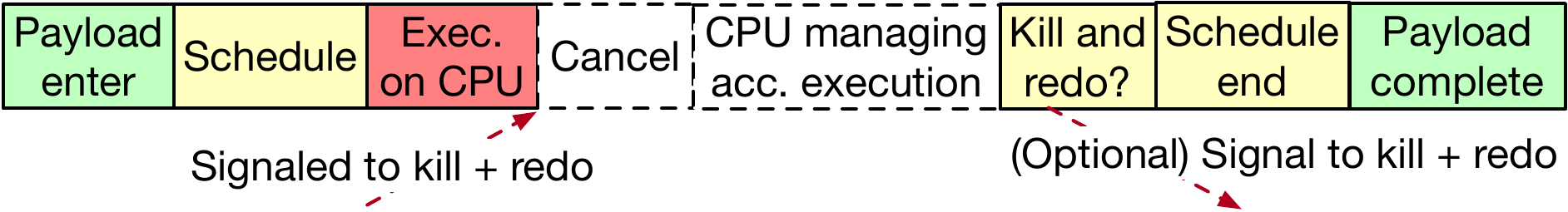}
        \caption{Payload lifetime example where a payload is placed on a CPU, then later interrupted and redone on an accelerator.}
        \label{fig:basiccpuruntime2}
    \end{subfigure}
    \begin{subfigure}[b]{0.48\textwidth}
        \centering
        \includegraphics[width=\linewidth]{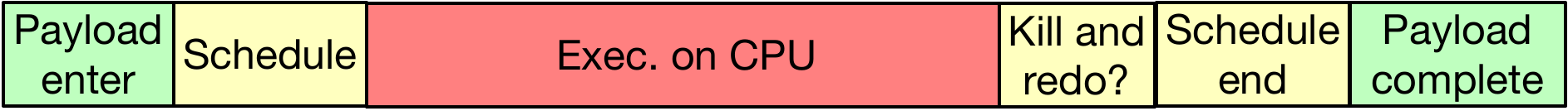}
        \caption{Payload lifetime example where a payload is placed on a CPU and cannot be interrupted.}
        \label{fig:basiccpuruntime1}
    \end{subfigure}
    \caption{Payload lifetime examples.}
    \label{fig:basicruntimes}
\end{figure}

Section \ref{sec:policies} and Section \ref{sec:payloadst} discuss the scheduling algorithms and payload streams to be used in the model. Section \ref{sec:predictr} provides a foundation for predictions in advanced scheduling policies. Section \ref{sec:model-results} lists our key contributions found using our model. 

\subsection{Scheduling Policies} \label{sec:policies} \label{sec:algos}
This section focuses on latency-reducing online greedy work-stealing policies where work can be preemptively stolen from long CPU operations and restarted on accelerators.
This property of restarting and redoing work has been minimally explored because prior scheduling typically focuses on larger atomic chunks (unlike this work, which deals with smaller RPC payloads) or on shared architectural state between resources (e.g., multiple CPUs with the same ISA or state transfer through memory).
The scheduler must ensure that restarting the operation after moving is faster than finishing the computation on a CPU to maximize utilization of high-priority accelerators.
Scheduling decisions occur asynchronously and online when payloads enter or exit the system and when accelerators are freed, leveraging payload variance to prioritize valuable work on accelerators for improved latency.

\begin{table}[t]
\centering
\caption{Scheduling policies.}
\label{tab:scheduling}
\small
\setlength\extrarowheight{3pt}
\begin{tabular}{ccc}
\toprule
\textbf{Work Redo} & \textbf{Policy} & \textbf{Description} \\
\midrule
\multirow{6}{*}{Work-Stealing}  %
  & SRTF & Shortest remaining time first \\ \cline{2-3}
  & LRTF & Longest remaining time first \\ \cline{2-3}
  & HSF & Highest speedup first \\ \cline{2-3}
  & MTSF & Most time saved first \\ \cline{2-3}
  & RAND & No runtime prediction \\ \cline{2-3}
  & ORACLE & Optimal decision combination \\
\midrule
\multirow{3}{*}{No Redo} %
  & GREED & Grab accelerator when available \\ \cline{2-3}
  & CPU & Use unlimited CPUs only \\ \cline{2-3}
  & ULTD & Use unlimited accelerators only \\ %
\bottomrule
\end{tabular}
\end{table}

\begin{figure*}[t]
    \centering
    \begin{subfigure}[b]{0.32\linewidth}
        \centering
        \includegraphics[width=0.9\linewidth]{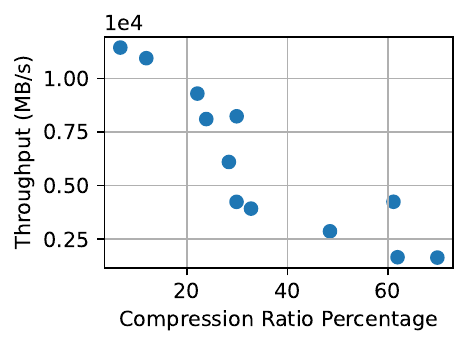}
        \caption{Decomp. throughput vs. comp. ratio.}
        \label{fig:decompacc_crvtput}
    \end{subfigure}
    \hfill
    \begin{subfigure}[b]{0.32\linewidth}
        \centering
        \includegraphics[width=0.9\linewidth]{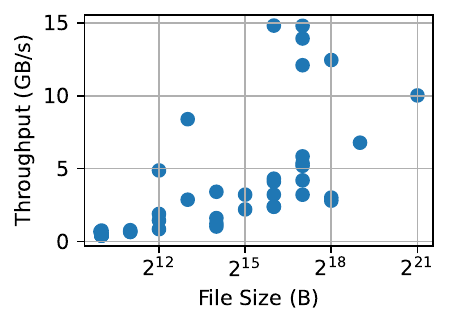}
        \caption{Decomp. throughput vs. file size.}
        \label{fig:decompacc_fsvtput}
    \end{subfigure}
    \hfill
    \begin{subfigure}[b]{0.32\linewidth}
        \centering
        \includegraphics[width=0.9\linewidth]{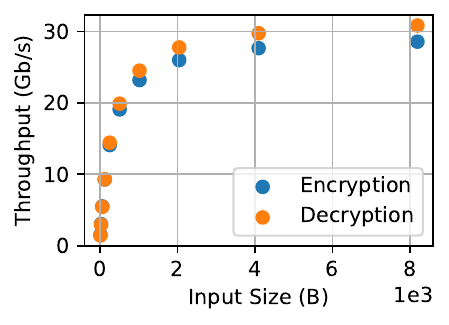}
        \caption{AES-128 ECB throughput vs. input size.}
       \label{fig:enccor}
    \end{subfigure}
    \caption{Scatter plots for throughput correlations. Decompression measured on a CDPU~\cite{karandikar2023cdpu} ZStd-accelerated Chipyard SoC with payloads from HyperCompressBench~\cite{karandikar2023cdpu}. Encryption measured on the Rocket core on the same SoC with custom synthetic payloads.}
    \label{fig:correlation}
\end{figure*}

For the first set of scheduling policies considered, we utilize runtime predictions to optimize latency, preempting CPU work and redoing work on accelerators. We first model shortest remaining time first (\texttt{SRTF}), which prioritizes payloads with the least remaining runtime. \texttt{SRTF} looks at the input set of payloads, determines (or predicts) the total amount of time left to run the payload, and chooses the shortest one. This is provably optimal in homogeneous contexts by allowing faster payloads to finish first, leaving the resources available faster. We also model longest remaining time first (\texttt{LRTF}), which prioritizes longest remaining runtime. However, both are non-optimal in heterogeneous contexts due to runtime-speedup mismatches—short workloads may have minimal acceleration while longer workloads achieve significant speedup. Thus, we model highest speedup first (\texttt{HSF}), prioritizing payloads with maximum speedup, which requires payload runtime prediction across CPUs and accelerators. Lastly, we model most time saved first (\texttt{MTSF}), prioritizing estimated time saved. \texttt{MTSF} requires predicting both runtime and completion time across all resources.

The second set of policies provides baselines for comparison. \texttt{GREED} uses accelerators only when available, avoiding preemption and restart costs. \texttt{RAND} randomly prioritizes payloads with preemption but no runtime predictions. \texttt{ORACLE} analyzes all possible prioritization combinations at any time point for optimal selection, measuring greedy algorithm performance loss. Finally, \texttt{CPU} and \texttt{ULTD} measure lower and upper performance bounds assuming infinite CPUs and accelerators, respectively.

\subsection{Payload Stream Composition} \label{sec:payloadst}
Next, we compose a stream of {\benchmarkname} payloads to run on the scheduled system.
To do so, we configure the stream to choose individual RPC stack payloads coming from a specific set of programs (e.g., choose compression request payloads from \texttt{P0} or \texttt{P2}).
After a specific set of programs is chosen, a random set of payloads from those programs (with different fills and counts) composes the remainder of the stream.
In addition, each payload in the stream is given an arrival time, the time when the payload enters the system, drawn from an exponential distribution parameterized by a user-provided arrival rate.
To provide multiple stream variations, we then create pairings of payload arrival times and payload orderings.
Finally, we associate pre-profiled results, obtained in Section~\ref{sec:analysis}, with each payload for use in both scheduler runtime predictions and ground truth expected runtimes.
These pre-profiled results dictate runtimes and speedups for both the x86 and \mbox{RISC-V}-based accelerated model.

\subsection{Turnaround Time Predictability} \label{sec:predictr}

Improved complex scheduling techniques require accurate runtime predictions for payloads being scheduled.
For RPC stack operations, runtimes for serialization, compression, and encryption can be predicted by using payload metadata that can be passed along the RPC stack.
Beginning with serialization and deserialization, Section~\ref{sec:analysis} demonstrates that serialization and deserialization payload runtimes are highly correlated with both the program run and the specific payload type.
When packing/unpacking data to/from a byte stream, the {\protobuf} class definition is needed to determine how to populate/depopulate {\protobuf} objects.
This unique identifier for the class can then be used in conjunction with other populated class members (e.g., using \texttt{ByteSizeLong} cached size data) to obtain an estimated runtime for serialization and deserialization (e.g., accessing a look-up table with estimates).
For decompression, accelerator throughput and runtime are correlated with both size and compression ratio as seen in data collected from a ZStd decompression accelerator running HyperCompressBench~\cite{karandikar2023cdpu} payloads and shown in Figure~\ref{fig:correlation}.
We expect a similar behavior across compression accelerators, as well as CPU execution.
Finally, for encryption and decryption, throughput correlates with message size since encryption algorithms process data in fixed-size blocks, as demonstrated by Rocket \mbox{RISC-V} SoC cryptography measurements in Figure~\ref{fig:enccor}.
\junsunmod{These correlations can be well fitted to simple low-order polynomial or reciprocal forms that require only a few arithmetic operations, incurring negligible overhead for prediction-based scheduling.}
Combined, all \textit{RPC stack component throughput and runtime estimates can be predicted effectively with minimal metadata}, leading to better scheduling outcomes.

\begin{figure*}[t]
    \centering
    \begin{subfigure}[b]{0.217\linewidth}
        \includegraphics[width=\linewidth]{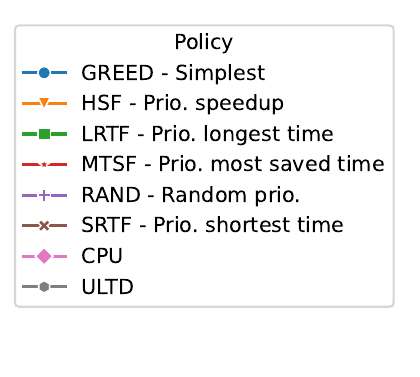}
        \vspace{2.2em}
    \end{subfigure}
    \begin{subfigure}[b]{0.257\linewidth}
        \centering
        \includegraphics[width=\linewidth]{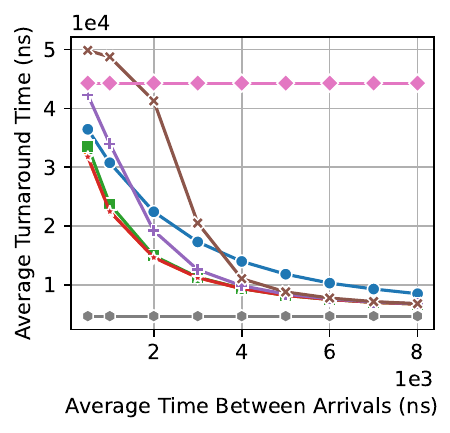}
        \caption{Average turnaround times}
        \label{fig:5modelavg}
    \end{subfigure}
    \hfill
    \begin{subfigure}[b]{0.246\linewidth}
        \centering
        \includegraphics[width=\linewidth]{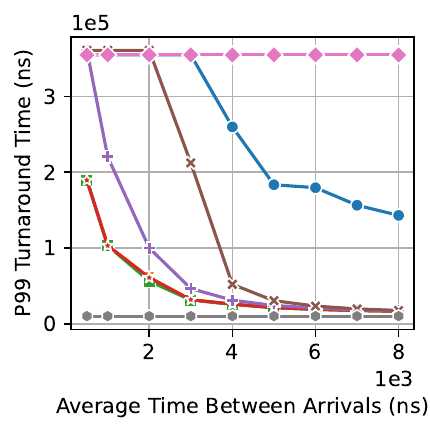}
        \caption{P99 turnaround times}
        \label{fig:5modelp99}
    \end{subfigure}
    \hfill
    \begin{subfigure}[b]{0.254\linewidth}
        \centering
        \includegraphics[width=\linewidth]{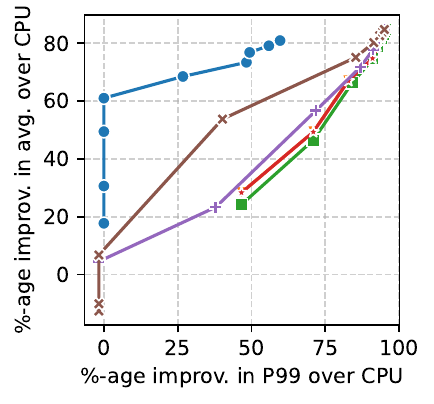}
        \caption{Avg. v. P99 turnaround times}
        \label{fig:5modelavgp99}
    \end{subfigure}
    \caption{Scheduling impact on average and P99 payload turnaround times for \texttt{P5}, a data processing platform, running on a modeled two-accelerator system with a 1$\mu$s kill/switch penalty.}
    \label{fig:comboavgp99me}
\end{figure*}

\subsection{Experimental Results} \label{sec:model-results}
Using the aforementioned model and payload stream, we model payload turnaround times, showing the impact on end-to-end latency.
This section demonstrates the following key contributions on accelerator scheduling from our model experimental results on compression payloads of a big-data processing program.
First, our work-stealing scheduling policies outperform non-work-stealing policies, achieving $1.5\times$ improvement in average and up to $5.7\times$ improvement in P99 latency compared to the simple \texttt{GREED} policy.
Second, the simplest greedy scheduling algorithm is suboptimal under resource contention for P99 latency, often matching CPU-only performance.
Third, work-stealing policies that prioritize payloads with short runtime like \texttt{SRTF} are less optimal because the scheduling benefits are outweighed by the kill/switch penalties, while policies focusing on longer payloads better amortize these costs.
Lastly, the best work-stealing policies achieve near-\texttt{ORACLE} performance, staying within 0.3-10.7\% of a scheduler that has perfect future knowledge.

\subsubsection{Methodology} By previously identifying that \texttt{P5}, a data analytics program, is amenable to scheduling, we model streams of 10,000 \texttt{P5} compression payloads sweeping mean inter-arrival times from 500ns to 8{$\mu$}s.
We set the kill or switch penalty of the model to 1$\mu$s, roughly matching the expected context switch penalty of modern x86 CPUs in Linux~\cite{weaver2013linux,ctxtsw} and ``killer microsecond''~\cite{barroso2017attack} penalties.
Other hyperparameters are empirically set based on initial profiling of the scheduling proof-of-concept, further discussed in Section~\ref{sec:x86}.
Finally, we set the number of modeled accelerators to two, to provide the modeled accelerators ample opportunities to optimize in-flight payloads.
Throughout the results, we measure the different scheduling policies' impact on average and P99 turnaround time per payload for all streams.
While average latency is useful for overall throughput of the system, P99 latency reduction is equally important to help resources hit service level objectives~\cite{barroso2017attack}.

\subsubsection{Results}
Figure~\ref{fig:comboavgp99me} shows the impact of modeled scheduling policies on average and P99 turnaround time.
In Figures~\ref{fig:5modelavg}~and~\ref{fig:5modelp99}, we see that \texttt{CPU} and \texttt{ULTD} provide upper- and lower-bounds surrounding the other algorithms. Despite arrival rate changes, these algorithms assume there are enough of each resource per payload and thus do not change.

Work-stealing policies demonstrate clear superiority over the non-work-stealing \texttt{GREED} policy. Figures~\ref{fig:5modelavg} and ~\ref{fig:5modelp99} show that \textit{the best work-stealing policies (\texttt{MTSF}, \texttt{HSF}, and \texttt{LRTF}) can provide 1.5$\times$ improvement in average latency and up to a 5.7$\times$ improvement in P99 latency over the simple \texttt{GREED} baseline at the same arrival rate}.
For the average latency, this improvement stems from two factors: better prioritization and \texttt{P5} payloads having both longer runtimes and greater speedup potential. \texttt{MTSF} and \texttt{HSF} prioritize payloads that have high benefit (i.e., high speedup or time saved), thus having accelerator resources best utilized for them. \texttt{LRTF} is useful here because for compression payloads, the long payloads see optimal speedup opportunities. The simplest preemptive greedy policy, \texttt{RAND}, which uses a random priority instead of estimating speedups and runtimes, reaches many of the perceived greedy work-stealing scheduling benefits. In this case, while the optimal payload may not be chosen, fast scheduling can occur without runtime predictions, providing benefits.
For the P99 latency, \texttt{MTSF}, \texttt{HSF}, and \texttt{LRTF} are optimal as they reduce the runtime of long payloads that increase P99 latency. \texttt{RAND} still provides the middle-ground performance. 

Next, focusing on \texttt{GREED}, we see that as congestion occurs (a shorter inter-arrival time, i.e., a higher arrival rate), latency increases as not enough accelerators are present for the amount of workloads entering the system. For P99, \texttt{GREED} even matches \texttt{CPU} performance at high contention rates since it has fewer opportunities to allocate high-benefit payloads to accelerators that are freed. 

The policy that performs worst is \texttt{SRTF}. The penalty for moving a payload from a CPU to an accelerator is increased for this policy due to scheduling small payloads that minimally offset high scheduling costs, as is general for all work-stealing policies. Under high contention, this can lead to worse results than just staying on a CPU for P99 latency, as shown when the inter-arrival time is between 0.5-1$\mu$s in Figure~\ref{fig:5modelp99}.

A way to view the difference in average versus P99 latency improvements is through Figure~\ref{fig:5modelavgp99}.
On the X-axis, we see improvements to P99 latency compared to the CPU-only P99 baseline, and similarly, see the average latency improvements compared to the CPU-only average baseline on the Y-axis.
Since each line is a plot over all arrival rates for a policy, we can see how each policy fares as contention changes, with the upper-right region representing low contention scenarios.
We see that greedy work-stealing policies extend further right (improving P99 latency) while roughly matching the height of the simplest \texttt{GREED} policy (achieving similar average latency improvements across contention levels).
Under high contention (toward the bottom-left of the plot), the optimal policies achieve better P99 latency while maintaining similar average latency compared to \texttt{GREED}.
Thus, \textit{while the policies have minimal improvements to overall average latency, they provide significant P99 latency gains.}

Finally, we measure a short compression payload stream (fewer than 10 payloads) (due to oracle modeling runtimes factorially increasing with each payload added) and notice that \textit{the best greedy work-steal policies are 0.3-10.7\% worse than the \texttt{ORACLE} scheduling policy for average payload turnaround times}, indicating the best policies overall are close to optimal.

\section{\junsunmod{Validating the Runtime Model against x86 Proof-of-Concept}} \label{sec:x86}
While our model in Section \ref{sec:runtimemodel} demonstrates the benefits of work-stealing scheduling policies, a proof-of-concept implementation is essential to validate these findings under realistic conditions. Unlike the idealized model with constant switching penalties, a real implementation on x86 threads captures the complex, variable payload inter-arrival times and thread management costs. This section presents our proof-of-concept that validates the model's predictions and reveals an additional insight: for non-data-processing workloads with predominantly small payloads, simple greedy scheduling suffices because \junsunmod{thread switching} penalties dominate any benefits from sophisticated scheduling policies.

\subsection{x86 Proof-of-Concept Overview}
\begin{figure}[t]
    \centering
    \includegraphics[width=\linewidth]{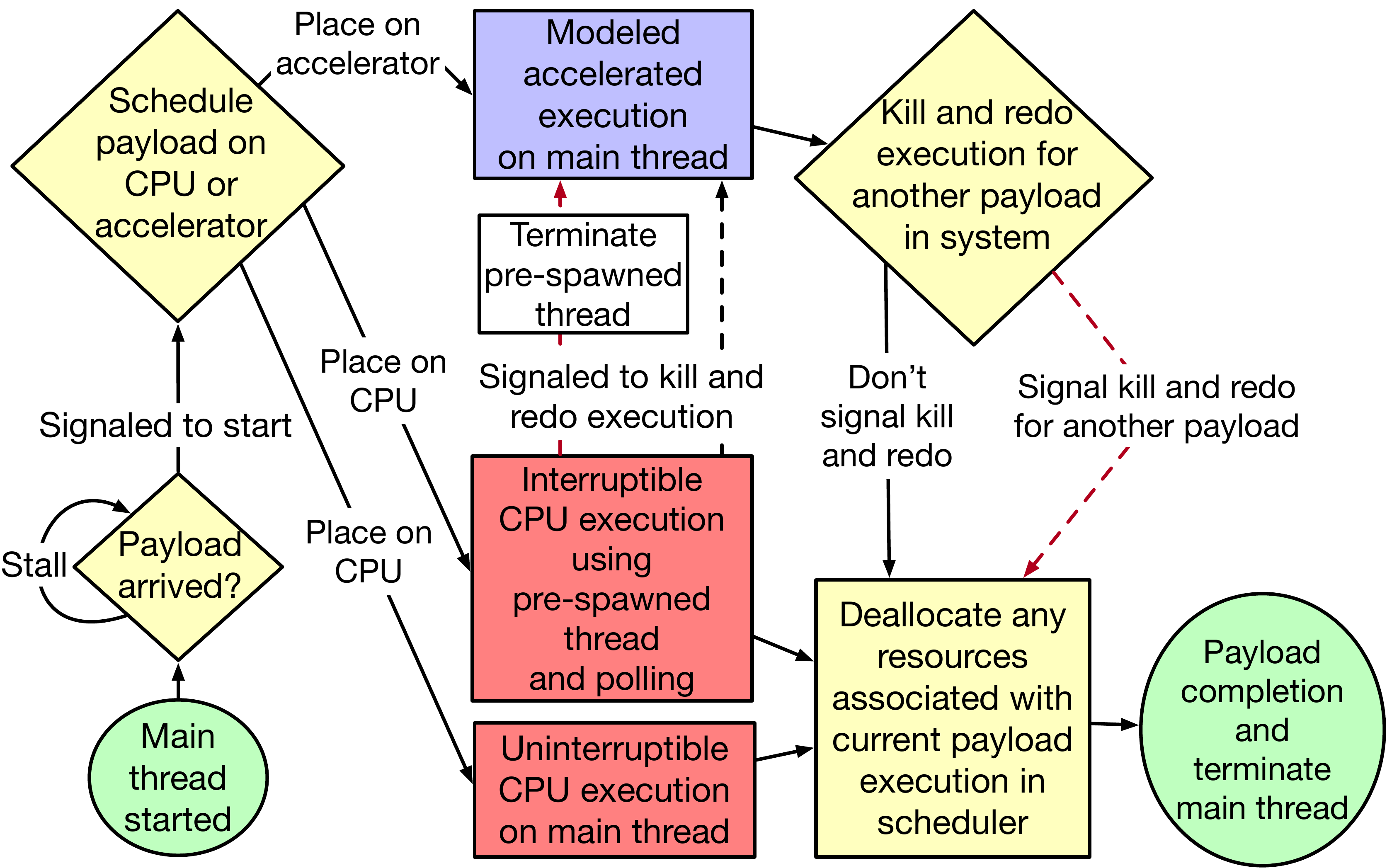}
    \caption{Proof-of-concept runtime diagram.}
    \label{fig:realruntimemodel}
\end{figure}

Figure~\ref{fig:realruntimemodel} demonstrates our proof-of-concept, implemented in C++ on an Intel Xeon 8175M AWS EC2 instance and adapted from Section~\ref{sec:runtimemodel}. Multiple RPC stack payloads run on either x86 threads or modeled accelerators to measure their end-to-end latencies. Accelerators are modeled as simple delay models with busywait spinlock delay loops to prevent unnecessary thread wakeup delays.

We reuse payload streams from Section~\ref{sec:payloadst}.
The proof-of-concept provides unique threads for each RPC operation to run at the specified inter-arrival time.
On system start, we pre-spawn multiple threads for payloads that wait in a spinlock to start on payload arrival, avoiding thread spawn penalties to properly model inter-arrival times of stream payloads.

\begin{figure}[t]
    \centering
    \begin{subfigure}[b]{0.48\textwidth}
        \centering
        \includegraphics[width=\linewidth]{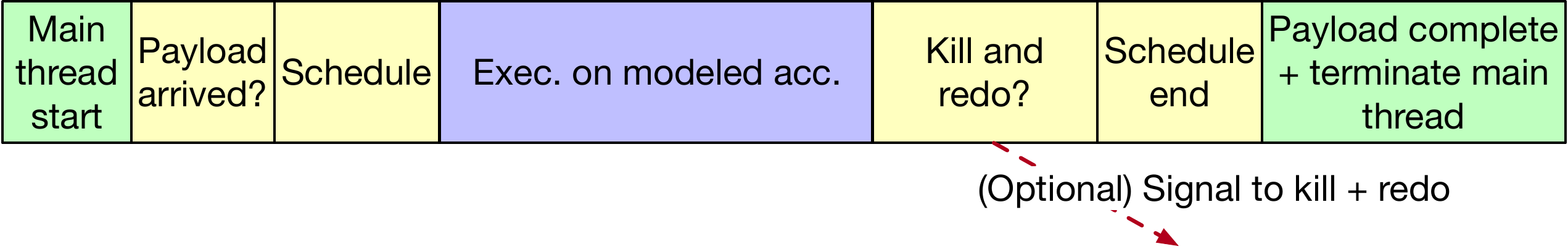}
        \caption{Payload lifetime example where a payload is placed on a modeled accelerator running on the main execution thread.}
        \label{fig:actualaccruntime}
        \vspace{1em}
    \end{subfigure}
    \begin{subfigure}[b]{0.48\textwidth}
        \centering
        \includegraphics[width=\linewidth]{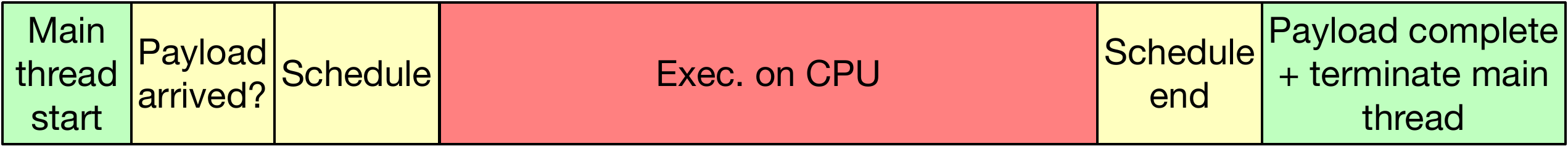}
        \caption{Payload lifetime example where a payload is placed on a CPU and cannot be interrupted. CPU execution is done on the main execution thread.}
        \label{fig:actualcpuruntime1}
        \vspace{1em}
    \end{subfigure}
    \begin{subfigure}[b]{0.48\textwidth}
        \centering
        \includegraphics[width=\linewidth]{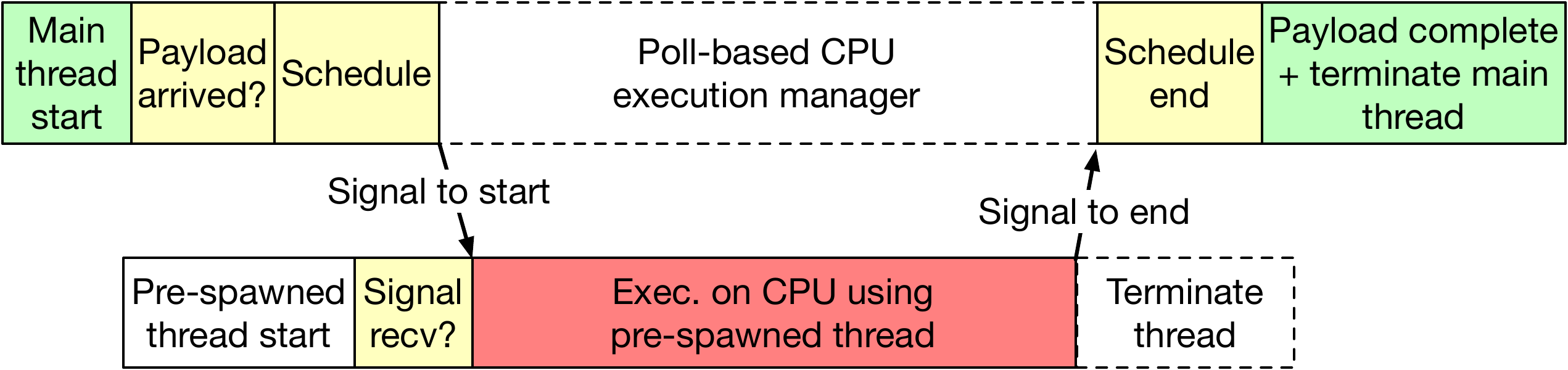}
        \caption{Payload lifetime example where a payload is placed on a CPU that can be interrupted. CPU execution is done on a separate pre-spawned thread.}
        \label{fig:actualcpuruntime2}
        \vspace{1em}
    \end{subfigure}
    \begin{subfigure}[b]{0.48\textwidth}
        \centering
        \includegraphics[width=\linewidth]{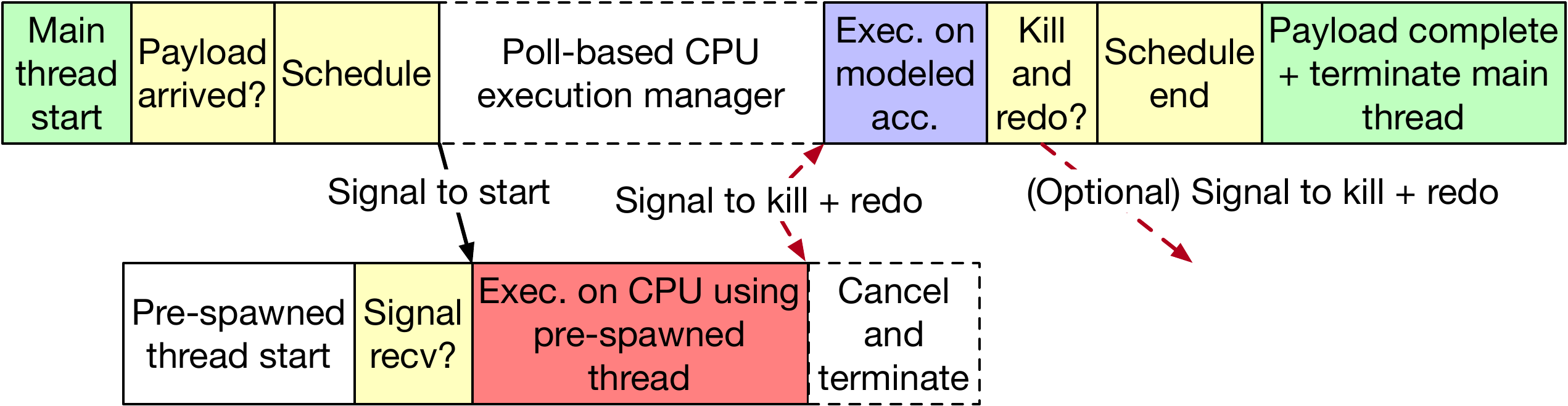}
        \caption{Payload lifetime example where a payload is placed on a CPU, then later interrupted and redone on a modeled accelerator. CPU execution is done on a separate pre-spawned thread, while modeled accelerator execution is done on the main execution thread.}
        \label{fig:actualcpuruntime3}
    \end{subfigure}
    \caption{Proof-of-concept payload lifetime examples.}
    \label{fig:actualruntimes}
\end{figure}

To implement work-stealing and redoing work on a modeled accelerator, the proof-of-concept uses additional pre-spawned worker threads for graceful cancellation at arbitrary times, avoiding context switch and thread spawn penalties to more closely match hardware penalties of canceling work without threading.
When CPU work moves to an accelerator, the associated thread is dropped, and the accelerator model runs inline on the main thread. Figure~\ref{fig:actualruntimes} demonstrates this thread management approach.

For cancellation, ideally custom hardware would interrupt CPU threads and change the program counter to accelerated code.
When doing so, any resources allocated to the CPU work must be deallocated.
However, operations like Snappy/ZStd compression and AES-256 encryption allocate no OS resources while {\protobuf} serialization uses pre-allocated arena-based memory, avoiding issues during cancellation.

Finally, the proof-of-concept avoids interrupting CPU work in degenerate cases by running work inline without pre-spawned threads, eliminating polling penalties. The proof-{\linebreak}of-concept has a hyperparameter that compares heuristic values against estimated payload runtimes to determine when to use pre-spawned threads versus inline execution.

\subsection{Experiment Results}
\label{sec:pocrun}

\begin{figure}[t]
    \centering
    \begin{minipage}{\columnwidth}
        \centering
        \vspace{0.37em}
        \includegraphics[width=0.942\linewidth]{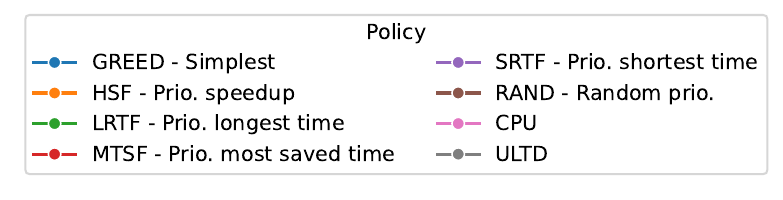}
        \vspace{-0.23em}
    \end{minipage}
    \begin{subfigure}[b]{0.475\columnwidth}
        \centering
        \includegraphics[width=\linewidth]{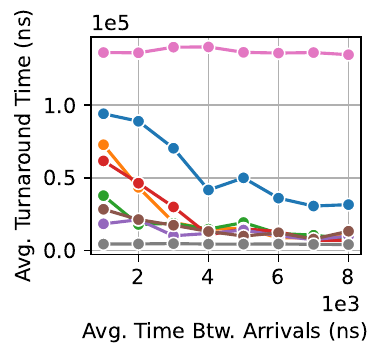}
        \caption{\texttt{P5} turnaround times}
        \label{fig:5pocavg}
    \end{subfigure}
    \hfill
    \begin{subfigure}[b]{0.495\columnwidth}
        \centering
        \includegraphics[width=\linewidth]{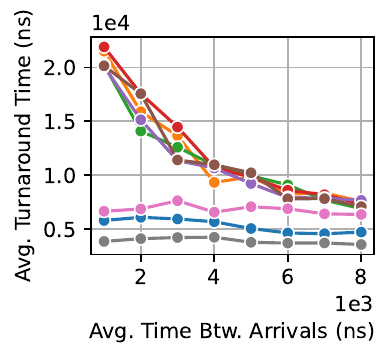}
        \caption{\texttt{P3} turnaround times}
        \label{fig:3pocavg}
    \end{subfigure}

    \caption{Scheduling policy impacts on average payload turnaround times for P5, a data analytics platform, and P3, a miscellaneous platform, compression payloads, running on a modeled single accelerator x86 C++-based proof-of-concept.}
\end{figure}

Using the created proof-of-concept, Figure~\ref{fig:5pocavg} shows the impact of the scheduling algorithms on payload average turnaround times.
For the proof-of-concept setup, we average results from streams of 8 compression payloads coming from \texttt{P5}, a data analytics platform, on an emulated CPU and single accelerator system running on a modern x86 Intel Xeon 8175M AWS EC2 virtual machine instance.
\junsunmod{
An 8-payload stream was constructed to balance having enough pre-spawned threads to complete both accelerator and CPU compression operations while avoiding the Linux host operating system preempting threads needed for the experiment. Additionally, the payload stream captures the scheduling behavior of a sampled window out of a full 10,000 payload run, similar to Section~\ref{sec:model-results}.
}
Similar to modeling results, we see that \texttt{CPU} and \texttt{ULTD} serve as upper and lower bounds of performance, while other scheduling policies fit in between.
Here, the simplest greedy baseline, \texttt{GREED}, serves as the worst policy, varying from 100$\mu$s to under 40$\mu$s when contention is reduced (i.e., when arrival time between payloads is increased).
All other algorithms, \texttt{HSF}, \texttt{LRTF}, \texttt{MTSF}, \texttt{RAND}, and \texttt{SRTF}, are more beneficial, with minor differences between them due to similar priorities chosen for each scheduling policy (as indicated by \texttt{RAND} being roughly equivalent).
\textit{This indicates that the data analytics stream, consisting of large runtimes, is amenable to scheduling in practice}, \junsunmod{consistent with our findings in Section~\ref{sec:model-results}.}

Figure~\ref{fig:3pocavg} shows the results when using a compression payload stream known not to be amenable to scheduling, \texttt{P3}.
Consisting of less varied and a majority of sub-1$\mu$s long payloads, we see that the simplest algorithm, \texttt{GREED}, avoiding movement from a CPU to an accelerator, is beneficial since context switching penalties can take longer than 1$\mu$s.
All other scheduling algorithms that work-steal are shown to be significantly worse due to these scheduling overheads of making predictions and moving work between resources.
Thus, \textit{the simplest algorithm (i.e., \texttt{GREED}) is sufficient for other non-varied and small payload programs, while longer data-analytic-like payloads can benefit from scheduling.}

\subsection{Model Validation}
We then use the x86 proof-of-concept of Section~\ref{sec:x86} to validate an ideal runtime model similar to that in Section~\ref{sec:runtimemodel}, ensuring that we can model longer complex payload streams.
To do so, we modify the ideal runtime model to account for multiple scheduling delays, such as the time it takes to schedule something, the time to cancel work, and the time to signal work start.
This is done by adding various hyperparameters representing these delays, which can be filled by measuring the corresponding delays given by the x86 proof-of-concept across all different programs, payload types (e.g., {\protobuf} serialization), and inter-arrival times spanning 1$\mu$s to 8$\mu$s.
Once the delays are collected and filled into the updated model, we then re-run the same payload stream on the updated model to measure the difference from the proof-of-concept.

\begin{figure}[t]
    \centering
    \begin{minipage}{\columnwidth}
        \centering
        \includegraphics[width=0.95\linewidth]{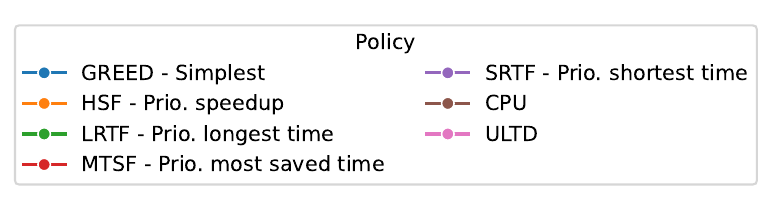}
    \end{minipage}
    \begin{subfigure}[b]{0.479\columnwidth}
        \centering
        \includegraphics[width=\linewidth]{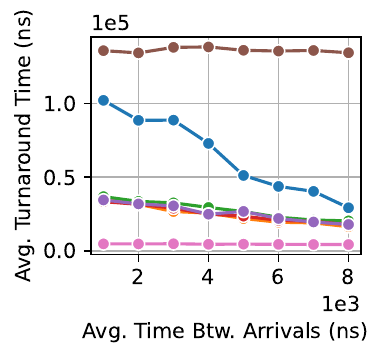}
        \caption{\texttt{P5} turnaround times}
        \label{fig:insert5pocavg}
    \end{subfigure}
    \hfill
    \begin{subfigure}[b]{0.501\columnwidth}
        \centering
        \includegraphics[width=\linewidth]{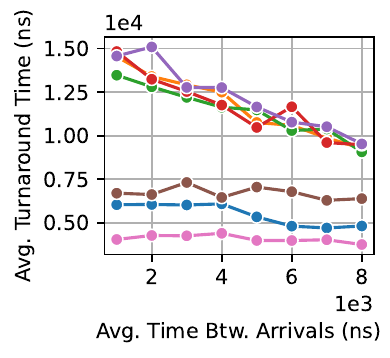}
        \caption{\texttt{P3} turnaround times}
        \label{fig:insert3pocavg}
    \end{subfigure}

    \caption{Scheduling policy impacts on average payload turnaround times for P5, a data analytics platform, and P3, a miscellaneous platform not amenable to scheduling, compression payloads, using an updated runtime model with inserted proof-of-concept delays and payload streams.}
    \label{fig:inserts}
\end{figure}

Figure~\ref{fig:inserts} demonstrates the updated runtime model results using compression payloads from a scheduling-amenable data analytics program (\texttt{P5}) and a non-amenable program (\texttt{P3}).
Other data analytics and non-amenable programs show similar behaviors to the programs chosen.
When correlated to Section~\ref{sec:pocrun}, we observe similar algorithm latency benefits across arrival rates.
Here, greedy work-stealing algorithms are still optimal for \texttt{P5} while simple algorithms such as \texttt{GREED} are still suitable for smaller payload programs such as \texttt{P3}.
\textit{When measured across all programs, all payload types, and any rate of contention (i.e., arrival rate), we see that the updated runtime model has less than a 17\% difference in average payload turnaround time}, demonstrating that the model is an accurate representation of the payload scheduling benefits.

\section{Future Work}
Our evaluation points to additional opportunities for broader applicability, improved robustness, and enhanced performance.
This section expands on these opportunities that strengthen and extend our scheduling exploration.

\subsection{Extending {\benchmarkname}} \label{ssec:futurework-benchmark}
Future work includes further looking into RPC workloads by extending {\benchmarkname} for known programs that have large long-running payloads, or examining other non-RPC workloads that have available accelerators, such as machine learning (e.g., scheduling neural network layers across contended accelerators).
Outside of industry, this includes running and analyzing open-source data processing datasets and systems, and correlating performance back to internal hyperscale datasets and systems.
An important part of the analysis will be finding payloads that need longer CPU runtimes, in order to amortize the scheduling overheads of moving payloads from CPUs to accelerators.
In addition, while {\benchmarkname}'s traffic driver supports an IPv4/6 loopback local mode, further work is needed to support Unix domain sockets (UDS) which are commonly used to obtain higher single-node non-networked performance.

\subsection{Improving the Scheduler} \label{ssec:futurework-scheduler}
First, Section~\ref{sec:predictr} demonstrates that runtimes for different RPC stack accelerated components can be reasonably predicted with enough metadata.
However, more work is needed to further harden the scheduling implementation to handle mispredicted payload runtimes, instead of our initial proof-of-concept that assumes accurate CPU runtime predictions.
This includes modifying the gRPC stack to pass all additional relevant metadata mentioned in Section~\ref{sec:predictr} to the scheduler (e.g., passing along serialized size information to the compression operation prediction).

Additionally, with an x86 proof-of-concept that does not include accelerators, transferring state from a CPU to an accelerator is currently modeled by multiple threads that are interrupted when asked to steal work. Instead, better mechanisms for when accelerators are available need exploration.
Examples include interrupting the CPU work when an accelerator can steal work, then, for that thread, moving the program counter of the core to accelerator initialization code, then continuing with the accelerated operation.

Moreover, we need to further look into how to dynamically change the scheduling policy based on the input stream of payloads instead of statically determining that a scheduling policy is optimal for only one dataset. Similar to modifying heuristics to disable work-stealing when it is not amenable, opportunities exist to use machine learning approaches on fleet-wide profiling to change policies.

Finally, more work can be done on hardware-based scheduling to reduce scheduling overheads. This includes extending existing accelerators to understand payloads being run (e.g., adding lookup tables to track pre-predicted data) as well as better hardware-assisted mechanisms to transfer state without context switching in the operating system.

\section{Conclusion}
In this work, we aim to accelerate RPCs, an integral and growing part of hyperscale systems, through opportunities to work-steal payloads from CPUs to accelerators, redoing work for improved per-payload latency.
To do so, we built a novel and open-sourced benchmark suite providing representative synthetic RPC payloads derived from top-fleet {\hyperscaler} workloads called {\benchmarkname}.
Using this benchmark suite, we measured and predicted payload runtimes using Chipyard and FireSim custom-built serialization, compression, and encryption accelerators.
Then, we built and correlated an accelerator greedy work-steal model to an x86 proof-of-concept (less than a 17\% difference between the two across all payloads tested), showing that data processing platform payloads are amenable to work-stealing algorithms.
By choosing payloads of high value, work-stealing algorithms that redo work when moving payloads from a CPU to an accelerator can improve P99 latency by over 5$\times$ without average latency degradation for payloads that have high variance and are greater than 1$\mu$s to run, while showing less than 11\% difference compared to an ideal oracle policy.
We also show that while these scheduling techniques are beneficial for data processing platform payloads, these techniques are not amenable to other fleet workloads that are smaller and less varied due to ``killer microsecond'' \junsunmod{thread switching} penalties.
Thus, throughout the rest of the fleet, the simplest greedy algorithm is sufficient for overall benefits.

From building benchmarks to co-design of optimal scheduling techniques using datacenter tax accelerators located within Chipyard and simulated on FireSim, this work demonstrates how end-to-end system co-design is possible for large latency improvements for hyperscale big-data processing platforms.
The lessons of this work apply beyond the hyperscale RPC context to any system with contended resources that lack architectural state transfer support for resuming work on different resources.

\bibliographystyle{IEEEtranS}
\bibliography{references}

\end{document}